\documentclass[twocolumn,amsmath,amssymb,superscriptaddress,longbibliography,reprint]{revtex4-1}

\newcommand{\IMSS}{Muon Science Laboratory, Institute of Materials Structure Science, High Energy Accelerator Research Organization (KEK-IMSS), Tsukuba, Ibaraki 305-0801, Japan}
\newcommand{\IMSSKENS}{Neutron Science Division, Institute of Materials Structure Science, High Energy Accelerator Research Organization (IMSS, KEK), Oho, Tsukuba, Ibaraki 305-0801, Japan}
\newcommand{\Sokendai}{Graduate Institute for Advanced Studies, SOKENDAI}
\newcommand{\SRI}{Sumitomo Rubber Industries Ltd., Kobe, Hyogo 651-0072 Japan}
\newcommand{\STFC}{ISIS Facility, STFC Rutherford Appleton Laboratory, Chilton, Oxfordshire OX11 0QX, United Kingdom}

\usepackage{multirow}
\usepackage{graphicx}
\usepackage[dvipdfmx]{color}
\usepackage{dcolumn}
\usepackage[version=3]{mhchem}
\usepackage{txfonts}
\usepackage{bm}
\usepackage{ulem}
\usepackage[utf8]{inputenc}
\usepackage[T1]{fontenc}
\usepackage{mathptmx}
\usepackage{etoolbox}
\usepackage[hypertex,colorlinks=true,linkcolor=black,citecolor=blue,filecolor=blue,urlcolor=blue,setpagesize=false,nesting=true]{hyperref}

\makeatletter
\def\@email#1#2{%
 \endgroup
 \patchcmd{\titleblock@produce}
  {\frontmatter@RRAPformat}
  {\frontmatter@RRAPformat{\produce@RRAP{*#1\href{mailto:#2}{#2}}}\frontmatter@RRAPformat}
  {}{}
}%
\makeatother

\begin{document}

\title{Polymer Dynamics in Low-$cis$ Polybutadiene Probed by Diamagnetic Muon Spin Relaxation:\\ Molecular Weight Dependence}

\author{S.~Takeshita}\affiliation{\IMSS}\affiliation{\Sokendai}
\author{H.~Okabe}\affiliation{\IMSS}
\author{M.~Hiraishi}\affiliation{\IMSS}
\author{K. M. Kojima}\thanks{Present Address: Center for Molecular and Materials Science, TRIUMF, Vancouver, B.C., V6T2A3, Canada}\affiliation{\IMSS}
\author{A.~Koda}\affiliation{\IMSS}\affiliation{\Sokendai}
\author{H.~Seto}\thanks{Present Address: Neutron Science and Technology Center, CROSS, Tokai, Ibaraki 319-1106, Japan}\affiliation{\IMSSKENS}
\author{F. L. Pratt}\affiliation{\STFC}
\author{T. Masui}\affiliation{\SRI}
\author{N.~Wakabayashi}\affiliation{\SRI}
\author{R.~Kadono}\thanks{email: ryosuke.kadono@kek.jp}\affiliation{\IMSS}
\date{\today}

\begin{abstract}
The molecular weight ($M_{\rm n}$) dependence of local polymer dynamics and molecular packing in low-$cis$ (amorphous) polybutadiene across the entanglement threshold ($M_{\rm n} = 0.45$k--3.3M Da) was systematically investigated via spin relaxation of diamagnetic muons bonded to the polymer chains. The observed effective linewidth $\Lambda_{\rm eff}(T)$ at the low-temperature limit exhibits a remarkable increase with decreasing $M_{\rm n}$, providing direct microscopic evidence for an increased spatial density of surrounding proton nuclear moments due to the enhanced local packing density in shorter chain systems. With increasing $T$, $\Lambda_{\rm eff}(T)$ exhibits a sharp decrease above $T^*$ due to the molecular motion, where $T^*$ shifts upward from $\approx$100 K to 150 K with decreasing $M_{\rm n}$ (opposite to the glass transition temperature $T_{\rm g}$). Furthermore, the effective fluctuation frequency $\nu_{\rm eff}(T)$ reveals a distinct dichotomy in relaxation modes: while a broad fluctuation mode attributed to the elemental (E) process featuring a distribution of activation energies persists across all molecular weights, highly cooperative multiple modes attributed to the Johari-Goldstein (JG) process emerges predominantly in the shorter-chain regime. These findings demonstrate the unique capability of muon spin relaxation to unravel spatial and temporal correlation of relaxation dynamics in polymers.
\end{abstract}
\maketitle

\section{Introduction}

Understanding the microscopic hierarchy of relaxation dynamics and spatial packing in glass-forming amorphous polymers across different molecular weights ($M_{\rm n}$) remains a fundamental challenge in soft matter physics \cite{Mark:13}. As the polymer chain length is reduced from ultra-high molecular weight (entangled elastomer regime) down to the oligomer regime below the entanglement threshold ($M_{\rm e}$), the physical state transitions from a entangled network to a non-entangled fluid. While macroscopic thermal characterizations such as Differential Scanning Calorimetry (DSC) primarily monitor global glass transition behavior ($T_{\rm g}$), local atomic-scale dynamics and sub-nanometer packing efficiency often exhibit complex, non-trivial variations that escape conventional probes.

Polymeric relaxation exhibits a wide hierarchy in space ($l \sim 10^{-9}$--$10^{-5}$ m), time ($\tau \sim 10^{-12}$--$10^0$ s), and in energy ($E_{\rm a}\sim 10^{-3}$--$10^{0}$ eV). Around $T_{\rm g}$, local segmental motions give rise to sub-processes known as the "elemental" (E) process (such as single-bond rotations and crankshaft motions, characterized by the specific relaxation time $\tau \sim 10^{-9}$--$10^{-11}$ s) and the Johari-Goldstein (JG) process (localized cage rearrangements, $\tau \sim 10^{-5}$--$10^{-8}$ s) that precede the global cooperative $\alpha$-relaxation \cite{Kanaya:99,Kanaya:14}. Although quasielastic neutron scattering (QENS), neutron spin echo (NSE), and nuclear magnetic resonance (NMR) have provided valuable insights into these relaxation bands, bridging the time window between $10^{-5}$ and $10^{-9}$ s at the atomic scale remains challenging \cite{Richter:88,Roessler:93}.

Muon spin relaxation ($\mu$SR) serves as a sensitive local magnetic probe capable of bridging this exact space-time gap. Implanted positive muons ($\mu^+$) thermalize into bulk matter and, in unsaturated organic polymers such as polybutadiene (PB), form two distinct states: paramagnetic Mu radicals ($\approx 65$\%) and diamagnetic Mu$^+$ states ($\approx 35$\%) covalently bonded to carbon atoms \cite{Takeshita:25}. While Mu radicals probe fast local bond dynamics ($\tau \sim 10^{-9}$--$10^{-11}$ s) associated with the E process \cite{Takeshita:25}, the diamagnetic Mu$^+$ state experiences time-dependent weak local magnetic fields ($|{\bm H}(t)| \approx$ a few Oe) generated by surrounding proton ($^1$H) nuclear moments. The fluctuation sensitivity window of Mu$^+$ lies in the range of $\tau \sim 10^{-5}$--$10^{-9}$ s, rendering it an ideal probe for studying slower segmental relaxations, such as the JG process and local chain packing.

When the fluctuations of local magnetic fields is induced by the incoherent motion of proton nuclei on polymer chains, it must be considered that both static and dynamic components coexist in ${\bm H(t)}$. The time correlation of such fluctuations is described by the Edwards-Anderson (EA) autocorrelation function \cite{Edwards:75,Ito:24,Kadono:26b}, 
\begin{equation}
C_{\rm EA}(t) =\frac{\langle {\bm H}(t){\bm H}(0)\rangle} {\Lambda^2/\gamma_\mu^2}=  (1-\Phi) + \Phi e^{-\nu t}, \label{acfEA}
\end{equation}
where $\langle ...\rangle$ is the statistical average over the canonical ensemble, $\Phi$ is the EA parameter to represent the dynamical portion of ${\bm H(t)}$ that fluctuates with a rate $\nu$, $\gamma_\mu$ is the muon gyromagnetic ratio ($= 2\pi \times 13.553$ kHz/Oe, $\Lambda$ is the static linewidth.  The spin relaxation (depolarization) is then described by the extended Kubo-Toyabe function, $G_z^{\rm EA}(t;\Lambda,\nu,\Phi)$ which is derived by Monte Carlo simulations \cite{Ito:24}. Practically, since $G_z^{\rm EA}(t)$ cannot be obtained in an analytically closed form, the standard KT function $G_z^{\rm L}(t;\Lambda_{\rm eff},\nu_{\rm eff})$ is used as an approximation in actual data analysis with $\Lambda_{\rm eff}$ and $\nu_{\rm eff}$ being the effective linewidth and its fluctuation rate. 

However, understanding the behavior of these effective parameters is highly nontrivial and often leads to misinterpretations. (As a matter of principle, the EA parameter has not been taken into account in previous $\mu$SR studies on polymers \cite{Pratt:00,Pratt:03,Pratt:05,Kanaya:15,Mashita:16,Mashita:25,Pratt:16}, and first introduced in those using Mu radicals \cite{Takeshita:24,Takeshita:25,Nakamura:25,Kadono:25}.) We recently developed an empirical model for the diamagnetic Mu states that analytically derives the relationship between the parameters of these two functions \cite{Kadono:26b}. By utilizing this model, we were successful to derive the information on the ion dynamics in energy materials directly from the temperature dependence of $\Lambda_{\rm eff}(T)$ and $\nu_{\rm eff}(T)$ \cite{Kadono:26b}. 

In this paper, we present a comprehensive $\mu$SR study on low-$cis$ polybutadiene (PBL) across a wide range of molecular weights ($M_{\rm n} = 0.45$k, 1.90k, 32.5k, and 3.3M Da), where the empirical model plays a crucial role. The linewidth at the low-temperature limit ($\Lambda=\Lambda_{\rm eff}(T\rightarrow0)$) exhibits a remarkable increase with decreasing $M_{\rm n}$, providing direct microscopic evidence for an increased spatial density of surrounding proton nuclear moments, i.e., enhanced local packing density in shorter chain systems. In addition, the onset temperature $T^*$ for the fast fluctuation of the $\Phi$ component inferred from $\Lambda_{\rm eff}(T)$ increases with decreasing $M_{\rm n}$,  in marked contrast to an opposite trend in $T_{\rm g}$ determined by DSC. These findings are naturally explained by an elevated potential energy barrier for segmental jumps induced by the denser local packing in shorter chains. Furthermore, the effective fluctuation frequency $\nu_{\rm eff}(T)$ reveals a distinct dichotomy in relaxation modes: while a fluctuation mode attributed to the E process featuring a broad distribution of activation energies persists across all molecular weights, multiple sharp modes with higher activation energies attributed to the JG process emerges predominantly in the short-chain regime ($M_{\rm n} \le 2$k). These results demonstrate that it is essential to take EA-type autocorrelation functions into account when investigating local molecular dynamics using $\mu$SR; they also open up the possibility of quantitatively examining the details of low-energy excitation modes in polymer glasses through the time window of $\mu$SR.

 
\section{Samples and $\mu$SR Experiment}

PBL samples with four distinct polymer lengths were investigated: number-average molecular weights $M_{\rm n} = 3.3$M (PBL-P), 32.5k (PBL-33k), 1.90k (PBL-2k), and 0.45k Da (PBL-0.5k). The 3.3M sample was obtained from commercial sources, while the 32.5k and 1.90k samples were supplied by Polymer Source Inc., and the 0.45k sample by Scientific Polymer Products Inc. The chemical compositions and glass transition temperatures ($T_{\rm g}$) determined by DSC are summarized in Table \ref{tab1}. In low-$cis$ PB, $cis$-1,4, $trans$-1,4, and 1,2-$vinyl$ isomers are linked statistically (randomly) along the polymer chain, resulting in a fully amorphous structure.

\begin{table}[t]
\caption{Composition and properties of low-$cis$ polybutadiene (PBL) samples: $M_{\rm w}$ and $M_{\rm n}$ are weight- and number-average molecular weights; $c$-, $t$-, and $v$- denote $cis$-, $trans$-, and $vinyl$-isomer content, respectively. $T_{\rm g}$ values were determined by DSC analysis. PBH-P refers to a high-$cis$ sample used as a reference.}\label{tab1}
\begin{tabular}{l|cc|ccc|c}
\hline\hline
Sample & $M_{\rm w}$ (Da) & $M_{\rm n}$ (Da) & $c$- (\%) & $t$- (\%) & $v$- (\%) & $T_{\rm g}$ (K) \\
\hline
PBL-P    & 4.6M  & 3.3M  & 40 & 50 & 10 & 176 \\
PBL-33k  & 33.5k & 32.5k & 46 & 46 & 8  & 180 \\
PBL-2k   & 2.05k & 1.90k & 49 & 40 & 11 & 172 \\
PBL-0.5k & 0.50k & 0.45k & 34 & 51 & 15 & 165 \\
\hline
PBH-P & 4.4M & 1.9M & 97 & 2 & 1 & 168 \\
\hline\hline
\end{tabular}
\end{table}

Each sample was prepared in a slab geometry ($3 \times 2.5$ cm$^2$, thickness 1.5--2.0 mm, enclosed in thin plastic cells for liquid/viscous samples at room temperature). Conventional longitudinal-field (LF) and zero-field (ZF) $\mu$SR measurements were performed at the S1 instrument (ARTEMIS) in the Materials and Life Science Experiment Facility (MLF), J-PARC, Japan, using a pulsed surface muon beam ($E_\mu \approx 4$ MeV). Additional continuous-beam measurements were conducted using the Lampf spectrometer on the M20 beamline at TRIUMF, Canada. Spin relaxation time spectra $A(t)$ were recorded in the temperature range 50--320 K under ZF, LF (0--20 Oe), and weak transverse field (TF $\approx 20$ Oe) conditions, and analyzed via $\chi^2$ minimizations using the ``musrfit'' code \cite{musrfit}.

\section{Local Structure of Diamagnetic $\text{Mu}^+$}

In contrast to hydrogenation reactions under thermal equilibrium, the Mu addition process involves  local electronic excitation of host atoms by the transfer of the incident $\mu^+$ kinetic energy ($E_\mu$) along its path via ionization and scattering.  Particularly in organic molecules with unsaturated bonds, this leads to the dissociation of double bonds where Mu may add to one of these atoms bearing unpaired electrons generated by the dissociation. Together with another unpaired electron and radiolytic free electrons supplied near the Mu stopping position, this epithermal process may allow Mu to take various metastable states (relaxed-excited states) with comparable yields \cite{Hiraishi:22,Kadono:24a}. In fact, previous analysis on the high-$cis$ sample (PBH-P, see Table \ref{tab1}) has revealed that the relative yields of diamagnetic Mu and Mu radical states are $\approx$35\% and $\approx$65\%, respectively \cite{Takeshita:25}. Density Functional Theory (DFT) calculations performed on three-unit cis and trans oligomers using the B3LYP/cc-pVDZ hybrid method reveal that Mu$^+$ forms a stable covalent C--Mu bond, behaving as an ionized hydrogen defect on the polymer backbone \cite{Takeshita:25}.

\begin{figure}[t]
  \centering
  \includegraphics[width=0.88\linewidth,clip]{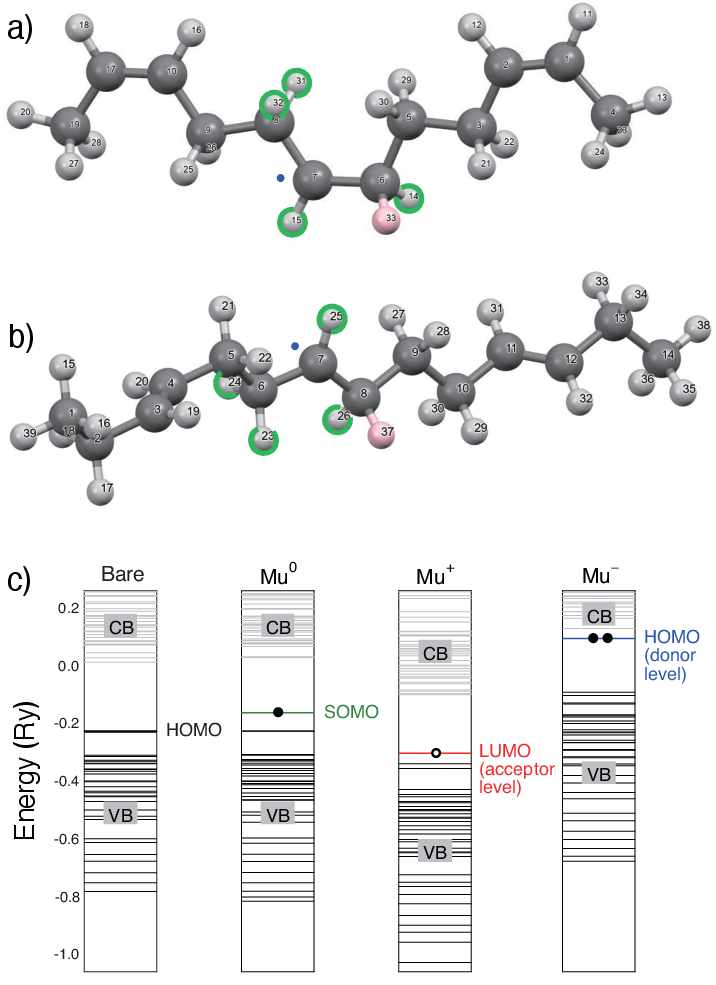}
  \caption{Local molecular structure of Mu radical in the three-unit oligomer of (a) $cis$- and (b) $trans$-PB. Dark sphere = carbon; Grey sphere = hydrogen, Pink sphere = Mu. Those highlighted by green circles indicate H atoms listed in Table \ref{DFTtbl}. (c) Molecular orbital levels on the three-unit oligomer PB, where HOMO, SOMO, LUMO denote the highest-occupied, single-occupied, and lowest-unoccupied molecular orbitals. VB and CB are the valence  and conduction bands into which bunches of levels evolve in a large system.
}
  \label{DFT}
\end{figure}
 
\begin{table}[b]
\begin{tabular}{c|cccccc}
\hline\hline
Isomer & Site & Atom & Spin density & $A$ (MHz) & $D_1$ (MHz) & $D_2$ (MHz) \\
\hline
\multirow{4}{*}{$cis$} &33 & Mu & 0.04 & 374.7 & 28.3 & 4.5 \\
 & 14 & H & 0.05 & 96.0 & 8.9 & 1.4 \\
 & 31/32 & H & 0.05 & 95.1 & 8.6 & 1.2 \\
 & 15 & H & $-0.04$ & $-58.7$ & $-38.9$ & 38.9 \\
 \hline
 \multirow{4}{*}{$trans$} &37 & Mu & 0.04 & 326.2 & 27.4 & 3.3 \\
 & 26  & H & 0.04 & 83.3 & 8.6 & 1.0 \\
 & 23/24 & H & 0.04 & 82.8 & 8.6 & 1.0 \\
 & 25 & H & $-0.04$ & $-60.5$ & $-39.6$ & 38.1 \\
\hline\hline
\end{tabular}
\caption{Hyperfine tensors of Mu radicals and those of H (NHF parameters) in the three-unit oligomer of $cis$- and $trans$-PB, where  $A$ is the isotropic term, $D_{1/2}$ is the dipolar term (without the factor $2\pi$). The site numbers are shown in Fig.~\ref{DFT}. Note that all these terms are quenched to zero in the Mu$^+$ state. }\label{DFTtbl}
\end{table}

In order to interpret the $\mu$SR results properly in this situation, the relative stability of different local electronic states and the expected hyperfine tensor for the Mu radical states are investigated by DFT calculations \cite{Pratt:16}. While calculations on short molecular segments are sufficient for the energetics of states, those for the hyperfine tensor are sensitive to extended spin delocalization and thus three-unit oligomers with $cis$- and $trans$-configurations are calculated. In these calculations, the equilibrium geometry is first determined efficiently using the semiempirical Hartree-Fock method PM3, and then the electronic properties including the hyperfine tensor are calculated using DFT with the Becke three-parameter Lee-Yang-Parr (B3LYP) functional and correlation-consistent polarized valence double zeta (cc-pVDZ) level with molecular geometries determined using the PM7 semiempirical method \cite{Stewart:13}. Quantum correction of the isotropic hyperfine coupling of Mu was performed by calibration against the Mu radical in benzene. 

 This semiempirical/DFT hybrid method was developed for Mu radical states and benchmarked against muon experimental data. For assessing the relative stability of the bound Mu states the larger basis set aug-cc-pVDZ is used, as calculation with this extended basis correctly determines the stability of the free H or Mu state with a reasonably accurate value for the electron affinity \cite{Pratt:16}.  Hyperfine parameters for Mu radicals and nuclear hyperfine (NHF) parameters for the nearby protons in $cis$- and $trans$-oligomers obtained with this method are listed in Table \ref{DFTtbl}. We note that the results HTF-$\mu$SR measurements on the PBH-P \cite{Takeshita:25} and PBL-3.3M sample (not shown) indicate that the isotropic hyperfine parameter is nearly identical between these samples ($A=300.4(3.9)$ MHz at ambient temperature).  These results show that there is little difference in the local structure of Mu radicals between $cis$- and $trans$-PB, suggesting that the same is true for the diamagnetic Mu states.

Because Mu$^+$ possesses a closed electron shell, it is free from strong electronic hyperfine interactions (i.e., $A$, $D_1$, and $D_2$ in Table \ref{DFTtbl} are quenched to zero) and experiences purely nuclear dipolar magnetic fields ${\bm H}(t)$ produced by surrounding proton nuclear moments. The dipolar field width calculated solely from intra-chain protons on the host PB chain yields $\Lambda_{\rm intra} \approx 0.196$ MHz. As shown below, the experimental static linewidth in PBL at low temperatures ($\Lambda \ge 0.45$ MHz) significantly exceeds $\Lambda_{\rm intra}$, confirming that Mu$^+$ directly senses inter-chain proton fields ($|{\bm r}_{\rm inter}| \approx 0.3$--0.5 nm). Thus, diamagnetic $\mu$SR provides a sensitive probe of inter-chain relative motions and local packing geometry.

\section{Data Analysis}

As shown below, the observed LF-$\mu$SR time spectra are well reproduced by the Lorentzian Kubo-Toyabe (LKT) function $G_z^{\rm L}(t;\Lambda,\nu)$, where $\Lambda$ is the static linewidth and $\nu$ is the  fluctuation frequency. This means that the local nuclear dipolar field distribution $n({\bm H})$ follows a Lorentzian shape:
\begin{equation}
n(H_\alpha) = \frac{1}{\pi} \frac{\Lambda / \gamma_\mu}{(\Lambda / \gamma_\mu)^2 + H_\alpha^2}, \quad (\alpha = x, y, z)
\end{equation}
where $\Lambda / \gamma_\mu$ is the half-width at half-maximum, which is perfectly in line with the situation in disordered polymer glasses. However, the Lorentz distribution has a problem that the mean value and standard deviation cannot be defined for it ($E(H)=\int_{-\infty}^{\infty} H\:n(H)dH=\infty$, $V(H)=E([H-E(H)]^2)=\infty$). Upon incorporating the effect of fluctuation (e.g., by the strong collision model), it yields an unphysical result in which no motional narrowing effect occurs. This problem stems from the fact that $n({\bm H})$ assigns a finite probability to ${\bm H}$ as $|{\bm H}|$ approaches infinity, and it can be resolved by taking into account that $n({\bm H})$ is cutoff at a maximum value determined by the distance between Mu and the nearest-neighbor proton nuclei. 
This is effectively ensured by approximating the spin relaxation function in the motional narrowing region as follows:
\begin{equation}
G_z^{\rm L}(t;\Lambda,\nu)\approx\exp\left(-\frac{2\Lambda^2\nu t}{\nu^2+\gamma_\mu^2 H_\parallel^2}\right),
\end{equation}
where $H_\parallel$ is the external LF.  This allows us to interpret  $\Lambda$ as equivalent with the linewidth $\Delta$ in the Gaussian Kubo-Toyabe function \cite{Hiraishi:26}.

 Nonetheless, the problem still remains that it is difficult to incorporate Eq.~(\ref{acfEA}) for the calculation of  $G_z^{\rm EA}(t;\Lambda,\nu,\Phi)$. A practical solution to this problem has been provided by using $G_z^{\rm L}(t;\Lambda_{\rm eff}$,$\nu_{\rm eff})$ as an approximation of $G_z^{\rm EA}(t;\Lambda,\nu,\Phi)$ (with $\Lambda_{\rm eff}$ and $\nu_{\rm eff}$ being the effective parameters) and deriving the analytical relationship between the parameters of the two spin relaxation functions \cite{Kadono:26b}. Here, to account for the complex relaxation process of polymer glass, we generalize Eq.~(\ref{acfEA}) as follows:
 \begin{equation}
C_{\rm EA}(t) =\frac{\langle {\bm H}(t){\bm H}(0)\rangle} {\gamma_\mu^2\Lambda^2}= (1- \sum_m \Phi_m) + \sum_m \Phi_m e^{-\nu_m t}, \label{acfEA2}
\end{equation}
where $m$ denotes the relaxation mode with the rate $\nu_m$. The corresponding relationship between two sets of parameters are then given by the following equations: 
\begin{equation}
\Lambda_{\rm eff}^2 \approx \Lambda^2 \left[ (1 - \sum_m \Phi_m) + \sum_m\frac{2(e^{-\nu_m} - 1 + \nu_m)}{\nu_m^2} \Phi_m \right], \label{tsm2}
\end{equation}
\begin{equation}
\nu_{\rm eff} \approx \sum_{m=0}^n \frac{2\Lambda_{{\rm p}m}^2 \nu_m}{2\Lambda_{{\rm p}m}^2 + \nu_m^2}, \label{nuKT2}
\end{equation}
with $\nu_m$ assumed to obey the Arrhenius equation
\begin{equation}
\nu_m = \nu_{m0} \exp\left(-\frac{E_m}{k_{\rm B} T}\right),\label{Arrhm}
\end{equation}
where $\Lambda_{{\rm p}m}$ is the phenomenological parameter to govern the peak position at $\nu_m = \sqrt{2} \Lambda_{{\rm p}m}$ determined by the crossover from motional broadening to narrowing regime for the $m$th mode \cite{Kadono:26b}. 

However, as discussed below, it turned out to be necessary to reduce the number of parameters in Eq.~(\ref{tsm2}) to obtain reasonable results for analyzing $\Lambda_{\rm eff}$, and we redefine it as follows.
\begin{equation}
\Lambda_{\rm eff}^2 \approx \Lambda^2 \left[ (1 - \sum_\alpha \Phi_\alpha) + \sum_\alpha\frac{2(e^{-\nu_\alpha} - 1 + \nu_\alpha)}{\nu_\alpha^2} \Phi_\alpha \right] \label{tsm3}
\end{equation}
\begin{equation}
\nu_\alpha = \nu_{\alpha0} \exp\left(-\frac{\overline{E}_\alpha}{k_{\rm B} T}\right),\:\:(\alpha={\rm E},\:{\rm JG})\label{Arrha}
\end{equation}
where the excitation mode with the lowest activation energy ($m=0$) is assigned to the E process (i.e., $\overline{E}_{\rm E}\equiv E_0$) and those with higher activation energies ($m\ge 1$) to the JG process. Therefore, $\overline{E}_{\rm JG}$, derived from $\Lambda_{\rm eff}(T)$ using Eqs.~(\ref{tsm3}) and (\ref{Arrha}) can be regarded as the average value of $E_m$ with $m\ge1$ derived from $\nu_{\rm eff}(T)$ using Eqs.~(\ref{nuKT2}) and (\ref{Arrhm}). Moreover, since it was suggested that the activation energy for the E process has a broad distribution due to local isomer randomness, a Gaussian distribution was assumed for $E_0$ with standard deviation $E_{\rm d}$:
\begin{eqnarray}
\nu_{\rm E}=\nu_0 &=& \nu_{00}\int \exp \left( -\frac{E}{k_{\rm B} T}\right)p(E;E_0)dE\nonumber\\ 
&=&\nu_{00} \exp \left( -\frac{E_0}{k_{\rm B} T} + \frac{E_{\rm d}^2}{2(k_{\rm B} T)^2} \right), \label{nuE}
\end{eqnarray}
where 
\begin{equation}
p(E;E_0) = \frac{1}{\sqrt{2\pi E_{\rm d}}}\exp\left(-\frac{(E-E_0)^2}{2E_{\rm d}^2}\right).\label{pE}
\end{equation}
Comparing these equations with Eq.~(\ref{Arrha}), $E_0$ can be regarded as corresponding approximately to $\overline{E}_{\rm E}$.

\begin{figure}[t]
\includegraphics[width=0.75\linewidth,clip]{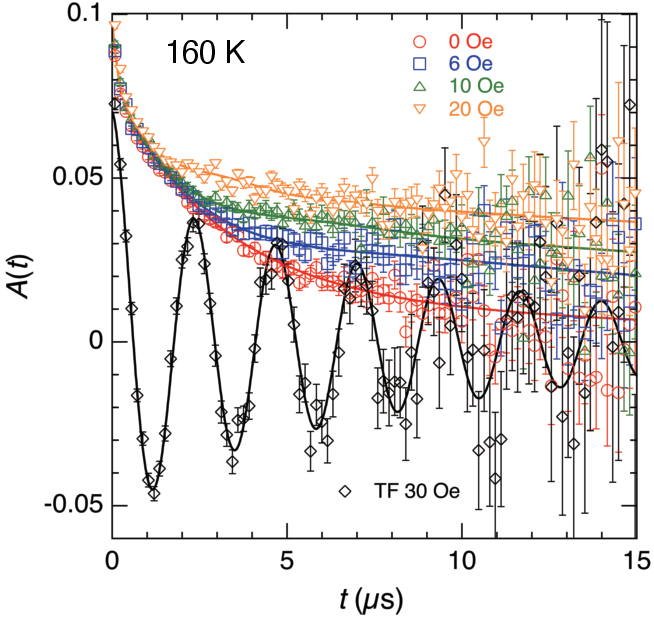}
\caption{Typical $\mu$SR time spectra in PBL-P sample measured at 160 K under various external magnetic fields, where solid lines show the best fit results using Eqs.~(\ref{ALF}) and (\ref{ATF}).}\label{tspecL}
\end{figure}

Based on the assumptions outlined above, the measured $\mu$SR spectra were analyzed using curve fitting using the following form:
\begin{equation}
A(t) \approx A_{\rm d} G_z^{\rm L}(t; \Lambda_{\rm eff}, \nu_{\rm eff}) + A_{\rm f} + A_{\rm p} e^{-\lambda_{\rm p} t}, \label{ALF}
\end{equation}
where $A_{\rm d}$ is the partial asymmetry for the diamagnetic Mu signal, $A_{\rm f}$ is the constant term including the contributions of the fast-fluctuating component and background, and $A_{\rm p}$ is the residual contribution of Mu radical signal. The attribution of the partial asymmetry to the Mu$^+$ state was crosschecked by comparing the spectra with those under a TF ($=H_\perp\simeq 20$--30 Oe), which was analyzed by the form
\begin{equation}
A(t)\approx  [A_{\rm d}\exp(-\Lambda_\perp t)+ A_{\rm f}]\cos(\gamma_\mu H_\perp t),\label{ATF}
\end{equation}
where $\Lambda_\perp$ is the transverse spin relaxation rate: the signals from Mu radicals under such a low TF are quenched by the nuclear hyperfine interactions (leading to $A_{\rm p}=0$) \cite{Takeshita:25}.
As shown in Fig.~\ref{tspecL}, we find that the $\mu$SR spectra observed in PBL samples are well reproduced by Eqs.~(\ref{ALF}) and (\ref{ATF}), indicating that $G_z{\rm L}(t; \Lambda_{\rm eff}, \nu_{\rm eff})$ serves as a good approximation of $G_z^{\rm EA}(t; \Lambda, \nu, \Phi)$.

\section{Result and Discussion}

\begin{figure}[t]
\includegraphics[width=0.65\linewidth,clip]{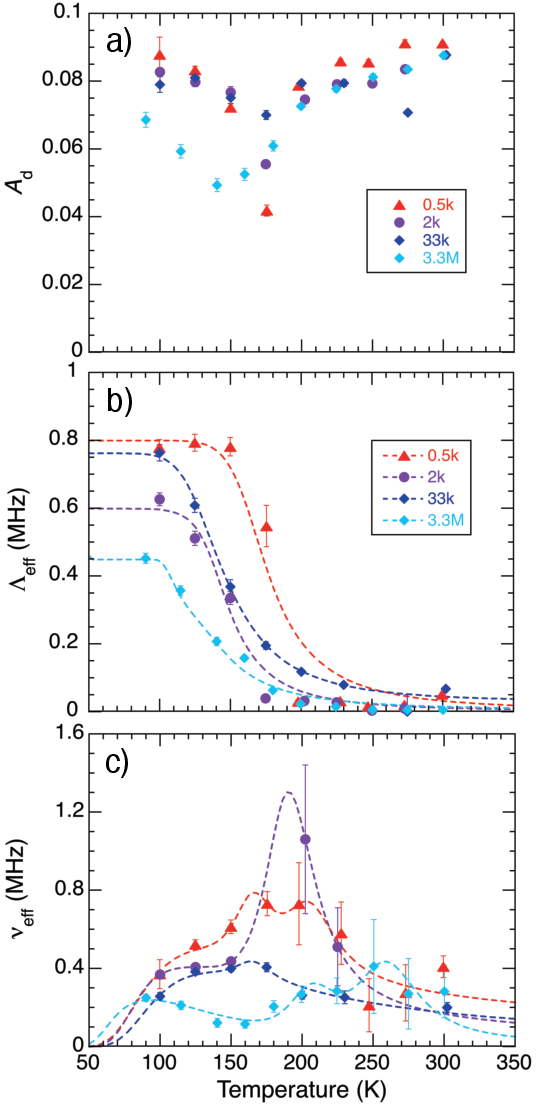}
\caption{Temperature dependence of (a) asymmetry $A_{\rm d}$, (b) effective linewidth $\Lambda_{\rm eff}$, and (c) fluctuation frequency $\nu_{\rm eff}$ deduced from LF-$\mu$SR spectra in PBL-$M_{\rm n}$ samples ($M_{\rm n} = 0.45$k, 1.90k, 32.5k, and 3.3M). Dashed lines in (b) and (c) represent best fits using Eqs.~(\ref{tsm2}) and (\ref{nuKT2}), respectively.}\label{params2}
\end{figure}

Figure \ref{params2} shows the temperature dependence of (a) $A_{\rm d}$, (b) $\Lambda_{\rm eff}$, and (c) $\nu_{\rm eff}$ obtained from global fits of multiple LF-$\mu$SR time spectra at each temperature points. 
$A_{\rm d}$ is approximately 0.09 at room temperature for all samples; this value includes the background asymmetry ($A_{\rm b}=0.013(2)$) arising from muons that have come to rest outside the sample. Since the total asymmetry expected under the same measurement conditions is 0.24, the yield of diamagnetic muons is $(0.09-A_{\rm b})/(0.24-A_{\rm b})=34$\%. This is nearly identical to the result for the PBH-P sample, suggesting that, at least at room temperature, the distribution of the muons' initial states does not depend on the polymer composition nor the chain length. On the other hand, $A_{\rm d}$ tends to decrease in the temperature range where $\Lambda_{\rm eff}$ decreases sharply with increasing temperature. This is interpreted as resulting from the fact that, because the fluctuation frequency of ${\bm H}(t)$ has a distribution (see below), the component with a rapidly decreasing depolarization rate originating from its high-frequency components was counted as the $A_{\rm f}$ component in the curve fits using Eq.~(\ref{ALF}).

\begin{figure}[t]
\includegraphics[width=0.98\linewidth,clip]{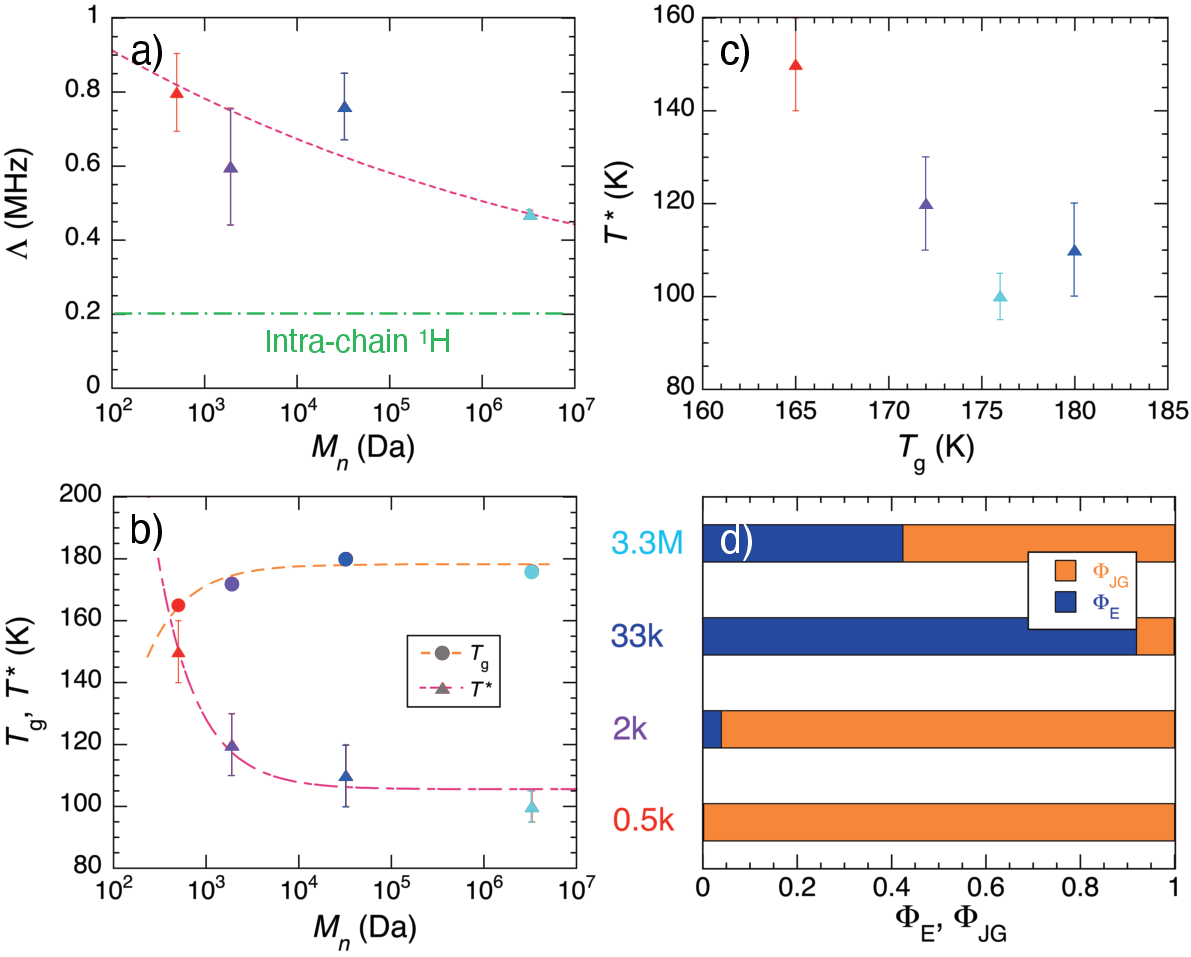}
\caption{Molecular weight dependence in PBL of (a) the low-temperature static linewidth $\Lambda$, and (b) glass transition temperature $T_{\rm g}$, and $T^*$, (c) $T_{\rm g}$ versus $T^*$, and (d) the EA parameters $\Phi_{\rm E}$ and $\Phi_{\rm JG}$ for the E and JG processes.  Dashed line in (a) and dashed [dot-dashed] line in (b) are  result of curve fits using Eqs.~(\ref{Lmw}) and (\ref{FF}) [(\ref{Tstr})], respectively.}\label{ejgls}
\end{figure}

\begin{figure}[t]
\includegraphics[width=0.98\linewidth,clip]{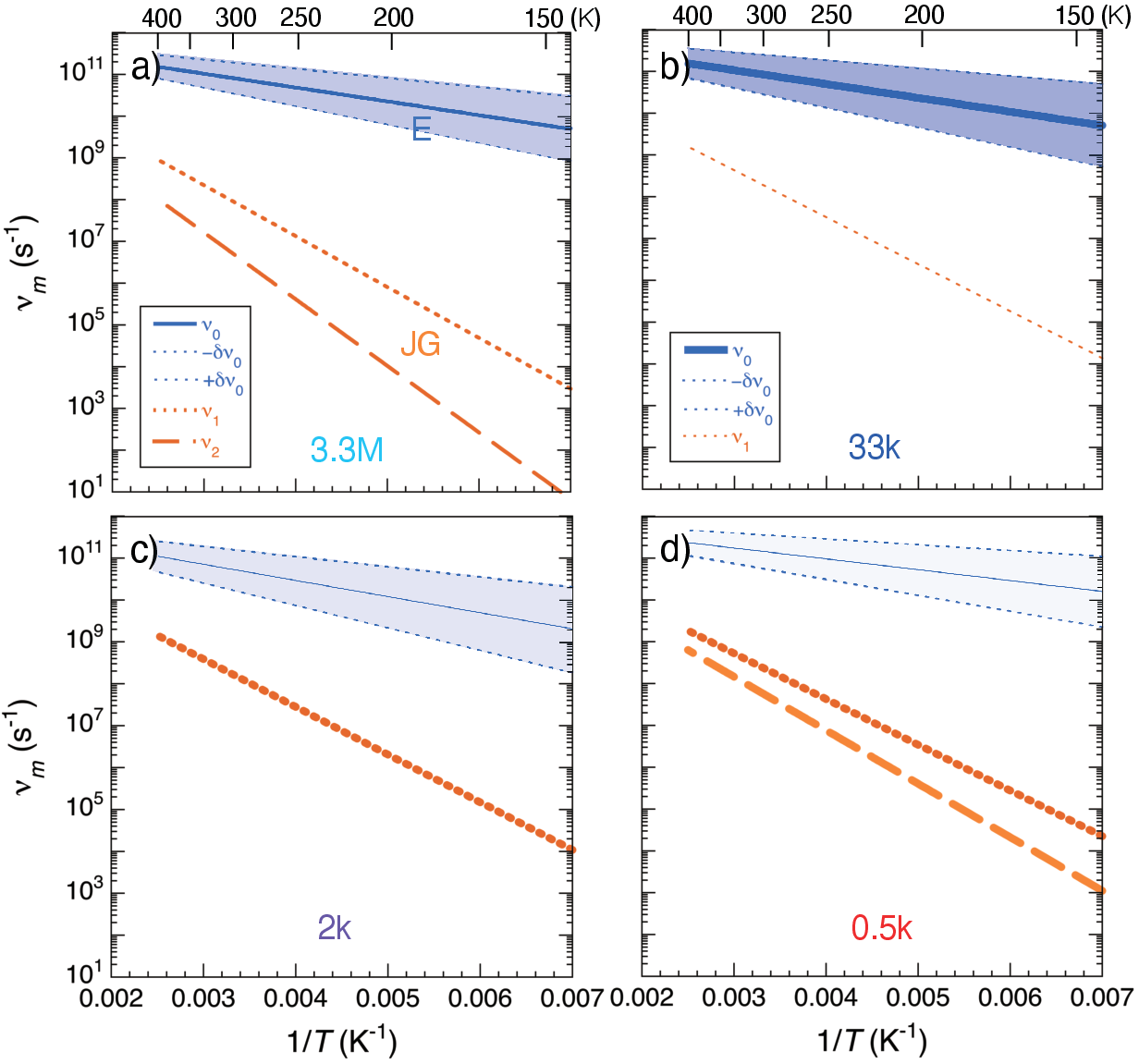}
\caption{Temperature dependence of $\nu_m$ derived from $\nu_{\rm eff}$ for $M_{\rm n}=3.3$M (a), 33k (b), 2k (c), and 0.5k (d). The hatching in the figure indicates the region bounded by $E_0 + E_{\rm d}$ ($+\delta\nu_0$) and $E_0 - E_{\rm d}$ ($-\delta\nu_0$), showing the distribution of the activation energy for the E process centered on $\nu_0$. The line thickness qualitatively indicates the magnitude of the EA parameters (Fig.~\ref{ejgls}(d)).   (See Table \ref{tabparam2} for the numerical value of each parameter.) }\label{numT}
\end{figure}

The temperature dependence of $\Lambda_{\rm eff}(T)$ and $\nu_{\rm eff}(T)$ are analyzed by curve fits using Eqs.~(\ref{tsm3}), (\ref{Arrha}) for $\Lambda_{\rm eff}$ and Eqs.~(\ref{nuKT2}), (\ref{Arrhm}), (\ref{nuE}), and (\ref{pE}) for $\nu_{\rm eff}$. However, since an analysis in which all physical quantities in these equations are treated as free parameters involves significant uncertainty, we assumed that the pre-exponential factor ($\nu_{m0}$) in Eq.~(\ref{Arrhm}) was fixed to $1\times10^{12}$ s$^{-1}$ (a value close to that of the E process). Furthermore, we presumed that the process with the activation energy close to 0.118 eV (2.69 kcal/mol) corresponds to the E process known for $cis$-PB \cite{Kanaya:14,Takeshita:25}, and that all modes exhibiting activation energies greater than this value originate from the JG process. The dashed lines in Figs.~\ref{params2}(b) and (c) shows the best fits, and the derived physical parameters in Eqs.~(\ref{nuKT2})--(\ref{pE}) are summarized in Figs.~\ref{ejgls}, \ref{numT}, and Table \ref{tabparam2}. 

Two striking molecular weight dependencies emerge from $\Lambda_{\rm eff}(T)$. First, as shown in Fig.~\ref{params2}(b) and Fig.~\ref{ejgls}(a), the low-temperature static plateau linewidth $\Lambda=\Lambda_{\rm eff}(T \rightarrow 0)$ exhibits a decreasing trend with increasing chain length. Secondly, the temperature $T^*$, above which $\Lambda_{\rm eff}$ exhibits a sharp drop due to the onset of motional narrowing, shifts to lower temperatures as $M_{\rm n}$ increases (see Fig.~\ref{ejgls}(b), where $T^*$ is defined as the temperature at which the curve fitted by Eq.~(\ref{tsm3}) decreases by 10\% from the plateau value at low temperatures, with the error  defined as the temperature range corresponding to that change). Even more interestingly, Figs.~\ref{ejgls}(b) and (c) show that $T^*$ exhibits a correlation with respect to $M_{\rm n}$ for $M_{\rm n}\le33{\rm k}$ Da that is opposite to that of $T_{\rm g}$. From Fig.~\ref{ejgls}(d), it can also be seen that this correlation corresponds to changes in the relative weights of the E process and the JG process ($\Phi_{\rm E}$ vs.~$\Phi_{\rm JG}$) with respect to local fluctuations.


Although the sample dependence of the effective fluctuation frequency $\nu_{\rm eff}(T)$ in Fig.~\ref{params2}(c) appears complex at first glance, it consists of a component that exhibits a broad temperature dependence common to all samples, as well as components that exhibit several peak structures. The former exhibits a broad peak (or shoulder) around 100--120 K with its base widening to higher temperatures, which is assigned to the E process with $E_0 \approx 0.05$--$0.08$ eV and $E_{\rm d} \approx 0.02$--0.03 eV (which correspond to $\overline{E}_{\rm E}\approx0.117$--0.125 eV in Eqs.~(\ref{tsm3})--(\ref{nuE})). The latter are characterized by prominent peaks ($m=1, 2$) corresponding to higher activation energies ($E_m \approx 0.22$--0.32 eV, attributed to the JG process) emerge strongly just above $T^*$ in short-chain samples ($M_{\rm n} \le $2k Da). Interestingly, the peak structure diminishes in PBL-33k, and replaced by those at higher temperatures in PBL-3.3M. 

\begin{table}[b]
\caption{Fitting parameters obtained for PBL samples using Eqs.~(\ref{tsm2})--(\ref{nuE}), where those of upper (lower) rows in each sample are from $\Lambda_{\rm eff}$ ($\nu_{\rm eff}$, with $\nu_{m0}$ fixed to $1\times10^{12}$ s$^{-1}$).  Asterisks (*) denote the Gaussian distribution width $E_{\rm d}$ of the activation energy. }\label{tabparam2}
\begin{tabular}{c|cc|cc}
\hline\hline
 & \multicolumn{2}{c|}{PBL-P (3.3M)} & \multicolumn{2}{c}{PBL-33k} \\
 $\alpha$ & E  & JG & E  & JG \\
\hline
 $\overline{E}_\alpha$ (eV) & 0.125 & 0.172  & 0.119 & 0.173 \\
 $\Phi_\alpha$ & 0.424 & 0.576 & 0.919 & 0.080 \\
 $\nu_{\alpha0}$ (s$^{-1}$) & $1.1\times10^{11}$ & $2.4\times10^{14}$ & $8.8\times10^{10}$ & $9.4\times10^{11}$ \\
\hline\hline
 $m$ & $\Lambda_{{\rm p}m}$ (MHz) & $E_m$ (eV) & $\Lambda_{{\rm p}m}$ (MHz) & $E_m$ (eV)\\
\hline
 0 & 0.487 & 0.065 (0.022*) & 1.14 & 0.065 (0.028*) \\
 1 & 0.32(17) & 0.262(14) & 0.12 & 0.223 \\
 2 & 0.51(13) & 0.317(12) & -- & -- \\
\hline\hline
 & \multicolumn{2}{c|}{PBL-2k} & \multicolumn{2}{c}{PBL-0.5k} \\
 $\alpha$ & E  & JG & E  & JG \\
\hline
 $\overline{E}_\alpha$ (eV) & 0.118 & 0.172 & 0.117 & 0.196 \\
 $\Phi_\alpha$ & 0.039 & 0.961  & 0.0015 & 0.9985 \\
 $\nu_{\alpha0}$ (s$^{-1}$) & $7.6\times10^{12}$ & $4.1\times10^{12}$ & $7.4\times10^{10}$ & $2.5\times10^{12}$ \\
\hline\hline
 $m$ & $\Lambda_{{\rm p}m}$ (MHz) & $E_m$ (eV) & $\Lambda_{{\rm p}m}$ (MHz) & $E_m$ (eV)\\
\hline
 0 & 0.650 & 0.076 (0.028*) & 1.68 & 0.051 (0.024*) \\
 1 & 1.42 & 0.226(4) & 0.44(55) & 0.217(2) \\
 2 & -- & -- & 0.44(39) & 0.254(19) \\
\hline\hline
\end{tabular}
\end{table}

The static linewidth $\Lambda$ is directly governed by the second moment of magnetic dipolar fields from surrounding proton nuclear magnetic moments:
\begin{equation}
\Lambda^2 = \Lambda_{\rm intra}^2 + \Lambda_{\rm inter}^2  \approx \gamma_\mu^2 \gamma_{\rm p}^2 \sum_j \left[\frac{1}{|{\bm r}_{j,{\rm intra}}|^6}+\frac{1}{|{\bm r}_{j,{\rm inter}}|^6}\right], \label{dlts}
\end{equation}
where $\gamma_{\rm p}$ is the proton nuclear gyromagnetic ratio ($=2\pi\times4.258$ kHz/Oe), ${\bm r}_j$ is the position vector from the muon to the $j$-th proton. Because intra-chain protons contribute a fixed baseline (estimated to be $\Lambda_{\rm intra} \approx 0.196$ MHz), any variation in $\Lambda$ directly reflects changes in the inter-chain proton contribution $\Lambda_{\rm inter}$, which is proportional to
 $\sum |{\bm r}_{j,{\rm inter}}|^{-3}$ with $|{\bm r}_{j,{\rm inter}}|$ being the distance between Mu$^+$ and inter-chain protons. The pronounced increase of $\Lambda$ from $0.45\text{ MHz}$ ($3.3\text{M}$) to $0.80\text{ MHz}$ ($0.45\text{k}$) demonstrates that the average $|{\bm r}_{j,{\rm inter}}|$ is reduced by a factor $(0.45/0.8)^{1/3}\approx0.83$  as polymer chain length is reduced. Microscopically, polymers with chain length longer than the entanglement threshold ($M_{\rm e} \approx 2\text{k}\text{ Da}$ for polybutadiene \cite{Fetters:94,Mark:07}) form highly entangled topological networks that create localized spatial voids and non-uniform free volume distributions. Conversely, short oligomers ($M_{\rm n}\le M_{\rm e}$) lack topological entanglements; unentangled short chains may pack together much more tightly and efficiently, resulting in a significantly higher microscopic spatial density of protons surrounding the Mu$^+$ probe.


The observed upward shift in $T^*$ for shorter chains presents an interesting contrast to naive expectation that $T^*$ may represent the glass transition temperature: a similar argument is found in the earlier $\mu$SR studies of polymers that a kink occurs around $T_{\rm g}$ in the temperature dependence of the spin relaxation rate \cite{Pratt:00,Pratt:03,Pratt:05,Kanaya:15,Pratt:16}.   Based on the standard Fox-Flory free-volume model \cite{Fox:50,Fox:55}, shorter chains possess higher chain-end concentrations, which typically increases macroscopically measured free volume $v_{\rm f}\propto1/M_{\rm n}$, leading to the reduction of $T_{\rm g}$ as,
\begin{equation}
T_{\rm g}\approx T_{\rm g}^\infty-\frac{K}{M_{\rm n}},\label{FF}
\end{equation}
where $T_{\rm g}^\infty$ is the glass transition temperature for polymers with infinite chain length, and $K$ is the constant given by
\begin{equation}
K=\frac{2\rho N_A\theta}{\varDelta\alpha},\label{FFcnst}
\end{equation}
with $\rho$ being the polymer density, $N_A$ the Avogadro number, $\theta$ the excess free volume associated with the polymer-chain ends, and $\varDelta\alpha$ being the difference between the thermal expansion coefficients of the glassy state and the liquid state. (Note that $\theta$ is not the total free volume $v_f$, but the free volume added by a single chain end.)  Indeed, DSC characterization shows that $T_{\rm g}$ exhibits a decreasing tendency (at least for $M_{\rm n}\le 33$k, and reasonably represented by Eq.~(\ref{FF}) with $T_{\rm g}^\infty=178(3)$ K and $K=7(2)\times10^3$ K$\cdot$Da (see Fig.~\ref{ejgls}(b)). On the other hand, $T^*$ may be given by the following empirical equation
\begin{equation}
T^*\approx T^*_\infty+\frac{K^*}{M_{\rm n}},\label{Tstr}
\end{equation}
where $T^*_\infty$ is the asymptotic temperature, and  $K^*$ is the phenomenological constant. Eq.~(\ref{Tstr}) yields a reasonable fit with $T^*_\infty=106(3)$ K and $K^*= 2.3(3)\times10^4$ K$\cdot$Da.

This apparent dichotomy between $T^*$ and $T_{\rm g}$ is resolved by considering the local packing density revealed by $\Lambda$. In short-chain oligomers, the tight local packing shrinks the immediate ``cage'' surrounding each polymer segment. Assuming that the cage size is inversely proportional to $M_{\rm n}^\beta$, $\Lambda$ may be given by
\begin{equation}
\Lambda^2\approx \Lambda_{\rm intra}^2+\left[\left(\frac{c}{M_{\rm n}}\right)^\beta\right]^2,\label{Lmw}
\end{equation}
where $c$ and $\beta$ are some constants.  The dashed line in Fig.~\ref{ejgls}(a) is the result of curve fit using Eq.~(\ref{Lmw}), which reasonably reproduces data with $\beta=0.07(1)>0$. 

Furthermore, it turns out that the excess free volume estimated by Eq.~(\ref{FFcnst}) is markedly small: Using $K \approx 7\times10^3$ K$\cdot$Da, $\rho \approx 0.95$ g/cm$^3$, and $\varDelta\alpha \approx 0.113/T_{g} \approx 6 \times 10^{-4}$ K$^{-1}$ as estimated from the Simha-Boyer empirical equation \cite{Simha:62}, we obtain $\theta \approx 4$ \AA$^3$. This is one order of magnitude smaller than the value for polystyrene ($\simeq45$ \AA$^3$), for example, and can be interpreted as reflecting the fact that PB molecules are relatively flexible and less susceptible to terminal effects. Thus, it can be concluded that while $T_{\rm g}$ is a thermodynamic quantity governed by free volume on a slow timescale ($\tau\sim10^2$ s), $T^*$ determined by $\Lambda_{\rm eff}(T)$ serves as the dynamical onset temperature where predominant local segmental motions enter the $\mu$SR time window ($\nu\sim\Lambda\sim10^{6}$--$10^{7}$ s$^{-1}$, i.e., $\tau\sim10^{-7}$--$10^{-6}$ s). Because $\mu$SR probes a much higher frequency regime than conventional thermal or mechanical measurements, $T^*$ reflects the local potential energy barrier of sub-nanometer cage dynamics rather than the cooperative structural arrest at $T_{\rm g}$.

Regarding the activation energy, the broad distribution of $E_{\rm E}$ can be attributed to the amorphous nature of the low-$cis$ PB which is common to all samples. This is in sharp contrast to the case of high-$cis$ PB where no such distribution has been observed \cite{Takeshita:25}.  Compared with the E process which govern the intra-chain dynamics, $E_{\rm JG}$ (or $E_1$ and $E_2$) associated with inter-chain dynamics is expected to be more sensitive to the local packing density. Although chain ends provide global fluid-like mobility at macro-scales, the local spatial confinement imposed by denser inter-chain packing raises the potential energy barrier for local segmental rotations and jumps. Consequently, higher thermal energy is required to initiate local motional narrowing, shifting $T^*$ for shorter chains to higher temperatures. This is consistent with the interpretation that $T^*_\infty$ is  the temperature at which the E-process becomes predominant in the polymer dynamics.


The thermal excitation spectrum inferred from $\nu_{\rm eff}(T)$ elucidates how chain length modifies the hierarchy of polymer relaxation.  The broad low-temperature fluctuation mode ($m=0$) exhibits a nearly invariant central activation energy ($E_0 \approx 0.05\text{--}0.08\text{ eV}$) and distribution width ($E_{\rm d} \approx 0.025\text{ eV}$) across all molecular weights. This confirms that the E process represents an intrinsic, intra-chain sub-segmental motion (e.g., rotational and/or crankshaft motions of individual C--C bonds) that is insensitive to overall chain length.

In contrast, the influence of cooperative JG process is relatively more enhanced in shorter chains. In long entangled chains ($3.3\text{M}$), local E process fluctuations dominate the relaxation spectrum (as inferred from $\Phi_{\rm E} \approx 0.42$). In contrast, in short oligomers ($2\text{k}, 0.5\text{k}$), sharp peak structures ($m=1, 2$) with higher activation energies ($E_{\rm JG} \approx 0.20\text{--}0.26\text{ eV}$) dominate the entire relaxation spectrum ($\Phi_{\rm JG} \rightarrow 0.99$).  It is naturally expected in unentangled short chains that localized cage rearrangements (the JG process) can occur cooperatively without being pinned by topological entanglements, leading to a prominent activation of JG modes near $T_{\rm g}$.

\section{Summary}

Using diamagnetic muon spin relaxation ($\text{Mu}^+$) as a probe of local molecular motion, we have systematically investigated the molecular weight dependence of local polymer dynamics and spatial packing in low-$cis$ polybutadiene across the entanglement threshold. The static dipolar linewidth $\Lambda$ at low temperature limit increases from 0.45 MHz in $3.3$M PB to 0.80 MHz in 0.45k PB, providing direct microscopic evidence that shorter unentangled oligomer chains exhibit significantly tighter inter-chain spatial packing. This local densification increases the local energy barrier for segmental jumps, delaying the onset temperature of motional narrowing in $\Lambda_{\rm eff}(T)$ to higher temperatures. Furthermore, while the localized elemental (E) process remains universal across all chain lengths, cooperative Johari-Goldstein (JG) relaxation modes become strongly enhanced in short unentangled chains. These findings suggest that local polymer dynamics, particularly at low molecular weights, may differ significantly from what would be intuitively expected based on macroscopic thermodynamic quantities such as $T_{\rm g}$ and free volume.

\begin{acknowledgments}
We thank the MLF staff for technical support during $\mu$SR experiments at J-PARC (Proposal No.~2014MS03) and the TRIUMF staff for assistance (Proposal No.~M1504). This work was supported by the Photon and Quantum Basic Research Coordinated Development (QBRCD) Program from MEXT, Japan. DFT calculations were performed on the STFC SCARF Compute Cluster.
\end{acknowledgments}


\begin{thebibliography}{29}%
\makeatletter
\providecommand \@ifxundefined [1]{%
 \@ifx{#1\undefined}
}%
\providecommand \@ifnum [1]{%
 \ifnum #1\expandafter \@firstoftwo
 \else \expandafter \@secondoftwo
 \fi
}%
\providecommand \@ifx [1]{%
 \ifx #1\expandafter \@firstoftwo
 \else \expandafter \@secondoftwo
 \fi
}%
\providecommand \natexlab [1]{#1}%
\providecommand \enquote  [1]{``#1''}%
\providecommand \bibnamefont  [1]{#1}%
\providecommand \bibfnamefont [1]{#1}%
\providecommand \citenamefont [1]{#1}%
\providecommand \href@noop [0]{\@secondoftwo}%
\providecommand \href [0]{\begingroup \@sanitize@url \@href}%
\providecommand \@href[1]{\@@startlink{#1}\@@href}%
\providecommand \@@href[1]{\endgroup#1\@@endlink}%
\providecommand \@sanitize@url [0]{\catcode `\\12\catcode `\$12\catcode
  `\&12\catcode `\#12\catcode `\^12\catcode `\_12\catcode `\%12\relax}%
\providecommand \@@startlink[1]{}%
\providecommand \@@endlink[0]{}%
\providecommand \url  [0]{\begingroup\@sanitize@url \@url }%
\providecommand \@url [1]{\endgroup\@href {#1}{\urlprefix }}%
\providecommand \urlprefix  [0]{URL }%
\providecommand \Eprint [0]{\href }%
\providecommand \doibase [0]{http://dx.doi.org/}%
\providecommand \selectlanguage [0]{\@gobble}%
\providecommand \bibinfo  [0]{\@secondoftwo}%
\providecommand \bibfield  [0]{\@secondoftwo}%
\providecommand \translation [1]{[#1]}%
\providecommand \BibitemOpen [0]{}%
\providecommand \bibitemStop [0]{}%
\providecommand \bibitemNoStop [0]{.\EOS\space}%
\providecommand \EOS [0]{\spacefactor3000\relax}%
\providecommand \BibitemShut  [1]{\csname bibitem#1\endcsname}%
\let\auto@bib@innerbib\@empty
\bibitem [{\citenamefont {Mark}\ \emph {et~al.}(2013)\citenamefont {Mark},
  \citenamefont {Erman},\ and\ \citenamefont {Roland}}]{Mark:13}%
  \BibitemOpen
  \bibfield  {author} {\bibinfo {author} {\bibfnamefont {J.~E.}\ \bibnamefont
  {Mark}}, \bibinfo {author} {\bibfnamefont {B.}~\bibnamefont {Erman}}, \ and\
  \bibinfo {author} {\bibfnamefont {C.~M.}\ \bibnamefont {Roland}},\ }\href
  {\doibase https://doi.org/10.1016/B978-0-12-394584-6.00001-7} {\emph
  {\bibinfo {title} {The Science and Technology of Rubber (Fourth Edition)}}}\
  (\bibinfo  {publisher} {Academic Press},\ \bibinfo {address} {Boston},\
  \bibinfo {year} {2013})\BibitemShut {NoStop}%
\bibitem [{\citenamefont {Kanaya}\ \emph {et~al.}(1999)\citenamefont {Kanaya},
  \citenamefont {Kawaguchi},\ and\ \citenamefont {Kaji}}]{Kanaya:99}%
  \BibitemOpen
  \bibfield  {author} {\bibinfo {author} {\bibfnamefont {T.}~\bibnamefont
  {Kanaya}}, \bibinfo {author} {\bibfnamefont {T.}~\bibnamefont {Kawaguchi}}, \
  and\ \bibinfo {author} {\bibfnamefont {K.}~\bibnamefont {Kaji}},\ }\bibfield
  {title} {\enquote {\bibinfo {title} {Local dynamics of some bulk polymers
  above ${T}_g$ as seen by quasielastic neutron scattering},}\ }\href {\doibase
  10.1021/ma970096q} {\bibfield  {journal} {\bibinfo  {journal}
  {Macromolecules}\ }\textbf {\bibinfo {volume} {32}},\ \bibinfo {pages}
  {1672--1678} (\bibinfo {year} {1999})}\BibitemShut {NoStop}%
\bibitem [{\citenamefont {Kanaya}\ \emph {et~al.}(2014)\citenamefont {Kanaya},
  \citenamefont {Inoue}, \citenamefont {Saito}, \citenamefont {Seto},\ and\
  \citenamefont {Yoda}}]{Kanaya:14}%
  \BibitemOpen
  \bibfield  {author} {\bibinfo {author} {\bibfnamefont {T.}~\bibnamefont
  {Kanaya}}, \bibinfo {author} {\bibfnamefont {R.}~\bibnamefont {Inoue}},
  \bibinfo {author} {\bibfnamefont {M.}~\bibnamefont {Saito}}, \bibinfo
  {author} {\bibfnamefont {M.}~\bibnamefont {Seto}}, \ and\ \bibinfo {author}
  {\bibfnamefont {Y.}~\bibnamefont {Yoda}},\ }\bibfield  {title} {\enquote
  {\bibinfo {title} {Relaxation transition in glass-forming polybutadiene as
  revealed by nuclear resonance {X}-ray scattering},}\ }\href {\doibase
  10.1063/1.4869541} {\bibfield  {journal} {\bibinfo  {journal} {J. Chem.
  Phys.}\ }\textbf {\bibinfo {volume} {140}},\ \bibinfo {pages} {144906}
  (\bibinfo {year} {2014})}\BibitemShut {NoStop}%
\bibitem [{\citenamefont {Richter}\ \emph {et~al.}(1988)\citenamefont
  {Richter}, \citenamefont {Frick},\ and\ \citenamefont {Farago}}]{Richter:88}%
  \BibitemOpen
  \bibfield  {author} {\bibinfo {author} {\bibfnamefont {D.}~\bibnamefont
  {Richter}}, \bibinfo {author} {\bibfnamefont {B.}~\bibnamefont {Frick}}, \
  and\ \bibinfo {author} {\bibfnamefont {B.}~\bibnamefont {Farago}},\
  }\bibfield  {title} {\enquote {\bibinfo {title} {Neutron-spin-echo
  investigation on the dynamics of polybutadiene near the glass transition},}\
  }\href {\doibase 10.1103/PhysRevLett.61.2465} {\bibfield  {journal} {\bibinfo
   {journal} {Phys. Rev. Lett.}\ }\textbf {\bibinfo {volume} {61}},\ \bibinfo
  {pages} {2465--2468} (\bibinfo {year} {1988})}\BibitemShut {NoStop}%
\bibitem [{\citenamefont {R{\"o}ssler}\ \emph {et~al.}(1993)\citenamefont
  {R{\"o}ssler}, \citenamefont {Sokolov}, \citenamefont {Eiermann},\ and\
  \citenamefont {Warschewske}}]{Roessler:93}%
  \BibitemOpen
  \bibfield  {author} {\bibinfo {author} {\bibfnamefont {E.}~\bibnamefont
  {R{\"o}ssler}}, \bibinfo {author} {\bibfnamefont {A.P.}\ \bibnamefont
  {Sokolov}}, \bibinfo {author} {\bibfnamefont {P.}~\bibnamefont {Eiermann}}, \
  and\ \bibinfo {author} {\bibfnamefont {U.}~\bibnamefont {Warschewske}},\
  }\bibfield  {title} {\enquote {\bibinfo {title} {Dynamical phase transition
  in simple supercooled liquids and polymers - an {NMR} approach},}\ }\href
  {\doibase https://doi.org/10.1016/0378-4371(93)90419-5} {\bibfield  {journal}
  {\bibinfo  {journal} {Physica A: Stat. Mech. Appl.}\ }\textbf {\bibinfo
  {volume} {201}},\ \bibinfo {pages} {237--256} (\bibinfo {year}
  {1993})}\BibitemShut {NoStop}%
\bibitem [{\citenamefont {Takeshita}\ \emph {et~al.}(2025)\citenamefont
  {Takeshita}, \citenamefont {Okabe}, \citenamefont {Hiraishi}, \citenamefont
  {Kojima}, \citenamefont {Koda}, \citenamefont {Seto}, \citenamefont {Masui},
  \citenamefont {Wakabayashi}, \citenamefont {Pratt},\ and\ \citenamefont
  {Kadono}}]{Takeshita:25}%
  \BibitemOpen
  \bibfield  {author} {\bibinfo {author} {\bibfnamefont {S.}~\bibnamefont
  {Takeshita}}, \bibinfo {author} {\bibfnamefont {H.}~\bibnamefont {Okabe}},
  \bibinfo {author} {\bibfnamefont {M.}~\bibnamefont {Hiraishi}}, \bibinfo
  {author} {\bibfnamefont {K.~M.}\ \bibnamefont {Kojima}}, \bibinfo {author}
  {\bibfnamefont {A.}~\bibnamefont {Koda}}, \bibinfo {author} {\bibfnamefont
  {H.}~\bibnamefont {Seto}}, \bibinfo {author} {\bibfnamefont {T.}~\bibnamefont
  {Masui}}, \bibinfo {author} {\bibfnamefont {N.}~\bibnamefont {Wakabayashi}},
  \bibinfo {author} {\bibfnamefont {F.~L.}\ \bibnamefont {Pratt}}, \ and\
  \bibinfo {author} {\bibfnamefont {R.}~\bibnamefont {Kadono}},\ }\bibfield
  {title} {\enquote {\bibinfo {title} {Molecular dynamics of
  $cis$-polybutadiene across the glass transition revealed by muonated-radical
  spin relaxation},}\ }\href {\doibase 10.1103/lzc5-7n6x} {\bibfield  {journal}
  {\bibinfo  {journal} {Phys. Rev. B}\ }\textbf {\bibinfo {volume} {111}},\
  \bibinfo {pages} {214208} (\bibinfo {year} {2025})}\BibitemShut {NoStop}%
\bibitem [{\citenamefont {Edwards}\ and\ \citenamefont
  {Anderson}(1975)}]{Edwards:75}%
  \BibitemOpen
  \bibfield  {author} {\bibinfo {author} {\bibfnamefont {S.~F.}\ \bibnamefont
  {Edwards}}\ and\ \bibinfo {author} {\bibfnamefont {P.~W.}\ \bibnamefont
  {Anderson}},\ }\bibfield  {title} {\enquote {\bibinfo {title} {Theory of spin
  glasses},}\ }\href {\doibase 10.1088/0305-4608/5/5/017} {\bibfield  {journal}
  {\bibinfo  {journal} {J. Phys. F: Metal Phys.}\ }\textbf {\bibinfo {volume}
  {5}},\ \bibinfo {pages} {965} (\bibinfo {year} {1975})}\BibitemShut {NoStop}%
\bibitem [{\citenamefont {Ito}\ and\ \citenamefont {Kadono}(2024)}]{Ito:24}%
  \BibitemOpen
  \bibfield  {author} {\bibinfo {author} {\bibfnamefont {T.~U.}\ \bibnamefont
  {Ito}}\ and\ \bibinfo {author} {\bibfnamefont {R.}~\bibnamefont {Kadono}},\
  }\bibfield  {title} {\enquote {\bibinfo {title} {Distinguishing ion dynamics
  from muon diffusion in muon spin relaxation},}\ }\href {\doibase
  10.7566/JPSJ.93.044602} {\bibfield  {journal} {\bibinfo  {journal} {J. Phys.
  Soc. Jpn.}\ }\textbf {\bibinfo {volume} {93}},\ \bibinfo {pages} {044602}
  (\bibinfo {year} {2024})}\BibitemShut {NoStop}%
\bibitem [{\citenamefont {Kadono}()}]{Kadono:26b}%
  \BibitemOpen
  \bibfield  {author} {\bibinfo {author} {\bibfnamefont {R.}~\bibnamefont
  {Kadono}},\ }\bibfield  {title} {\enquote {\bibinfo {title} {An empirical
  model for deriving information on ion dynamics from $\mu${SR} data via the
  conventional {Kubo-Toyabe} function analysis},}\ }\href
  {http://arxiv.org/abs/2610.16006} {\bibinfo  {journal} {arXiv:2610.16006}\
  }\BibitemShut {NoStop}%
\bibitem [{\citenamefont {Pratt}\ \emph {et~al.}(2000)\citenamefont {Pratt},
  \citenamefont {Blundell}, \citenamefont {Jest{\"a}dt}, \citenamefont
  {Lovett}, \citenamefont {Husmann}, \citenamefont {Marshall}, \citenamefont
  {Hayes}, \citenamefont {Monkman}, \citenamefont {Watanabe}, \citenamefont
  {Nagamine}, \citenamefont {Martin},\ and\ \citenamefont {Holmes}}]{Pratt:00}%
  \BibitemOpen
\bibfield  {journal} {  }\bibfield  {author} {\bibinfo {author} {\bibfnamefont
  {F.~L.}\ \bibnamefont {Pratt}}, \bibinfo {author} {\bibfnamefont {S.~J.}\
  \bibnamefont {Blundell}}, \bibinfo {author} {\bibfnamefont {Th.}\
  \bibnamefont {Jest{\"a}dt}}, \bibinfo {author} {\bibfnamefont {B.~W.}\
  \bibnamefont {Lovett}}, \bibinfo {author} {\bibfnamefont {A.}~\bibnamefont
  {Husmann}}, \bibinfo {author} {\bibfnamefont {I.~M.}\ \bibnamefont
  {Marshall}}, \bibinfo {author} {\bibfnamefont {W.}~\bibnamefont {Hayes}},
  \bibinfo {author} {\bibfnamefont {A.}~\bibnamefont {Monkman}}, \bibinfo
  {author} {\bibfnamefont {I.}~\bibnamefont {Watanabe}}, \bibinfo {author}
  {\bibfnamefont {K.}~\bibnamefont {Nagamine}}, \bibinfo {author}
  {\bibfnamefont {R.~E.}\ \bibnamefont {Martin}}, \ and\ \bibinfo {author}
  {\bibfnamefont {A.~B.}\ \bibnamefont {Holmes}},\ }\bibfield  {title}
  {\enquote {\bibinfo {title} {$\mu${SR} of conducting and non-conducting
  polymers},}\ }\href {\doibase https://doi.org/10.1016/S0921-4526(00)00297-0}
  {\bibfield  {journal} {\bibinfo  {journal} {Physica B: Condens. Matt.}\
  }\textbf {\bibinfo {volume} {289-290}},\ \bibinfo {pages} {625--630}
  (\bibinfo {year} {2000})}\BibitemShut {NoStop}%
\bibitem [{\citenamefont {Pratt}\ \emph {et~al.}(2003)\citenamefont {Pratt},
  \citenamefont {Blundell}, \citenamefont {Marshall}, \citenamefont
  {Lancaster}, \citenamefont {Husmann}, \citenamefont {Steer}, \citenamefont
  {Hayes}, \citenamefont {Fischmeister}, \citenamefont {Martin},\ and\
  \citenamefont {Holmes}}]{Pratt:03}%
  \BibitemOpen
  \bibfield  {author} {\bibinfo {author} {\bibfnamefont {F.~L.}\ \bibnamefont
  {Pratt}}, \bibinfo {author} {\bibfnamefont {S.~J.}\ \bibnamefont {Blundell}},
  \bibinfo {author} {\bibfnamefont {I.~M.}\ \bibnamefont {Marshall}}, \bibinfo
  {author} {\bibfnamefont {T.}~\bibnamefont {Lancaster}}, \bibinfo {author}
  {\bibfnamefont {A.}~\bibnamefont {Husmann}}, \bibinfo {author} {\bibfnamefont
  {C.}~\bibnamefont {Steer}}, \bibinfo {author} {\bibfnamefont
  {W.}~\bibnamefont {Hayes}}, \bibinfo {author} {\bibfnamefont
  {C.}~\bibnamefont {Fischmeister}}, \bibinfo {author} {\bibfnamefont {R.~E.}\
  \bibnamefont {Martin}}, \ and\ \bibinfo {author} {\bibfnamefont {A.~B.}\
  \bibnamefont {Holmes}},\ }\bibfield  {title} {\enquote {\bibinfo {title}
  {$\mu${SR} in polymers},}\ }\href {\doibase
  https://doi.org/10.1016/S0921-4526(02)01571-5} {\bibfield  {journal}
  {\bibinfo  {journal} {Physica B: Condens. Matt.}\ }\textbf {\bibinfo {volume}
  {326}},\ \bibinfo {pages} {34--40} (\bibinfo {year} {2003})}\BibitemShut
  {NoStop}%
\bibitem [{\citenamefont {Pratt}\ \emph {et~al.}(2005)\citenamefont {Pratt},
  \citenamefont {Lancaster}, \citenamefont {Brooks}, \citenamefont {Blundell},
  \citenamefont {Prokscha}, \citenamefont {Morenzoni}, \citenamefont {Suter},
  \citenamefont {Luetkens}, \citenamefont {Khasanov}, \citenamefont
  {Scheuermann}, \citenamefont {Zimmermann}, \citenamefont {Shinotsuka},\ and\
  \citenamefont {Assender}}]{Pratt:05}%
  \BibitemOpen
  \bibfield  {author} {\bibinfo {author} {\bibfnamefont {F.~L.}\ \bibnamefont
  {Pratt}}, \bibinfo {author} {\bibfnamefont {T.}~\bibnamefont {Lancaster}},
  \bibinfo {author} {\bibfnamefont {M.~L.}\ \bibnamefont {Brooks}}, \bibinfo
  {author} {\bibfnamefont {S.~J.}\ \bibnamefont {Blundell}}, \bibinfo {author}
  {\bibfnamefont {T.}~\bibnamefont {Prokscha}}, \bibinfo {author}
  {\bibfnamefont {E.}~\bibnamefont {Morenzoni}}, \bibinfo {author}
  {\bibfnamefont {A.}~\bibnamefont {Suter}}, \bibinfo {author} {\bibfnamefont
  {H.}~\bibnamefont {Luetkens}}, \bibinfo {author} {\bibfnamefont
  {R.}~\bibnamefont {Khasanov}}, \bibinfo {author} {\bibfnamefont
  {R.}~\bibnamefont {Scheuermann}}, \bibinfo {author} {\bibfnamefont
  {U.}~\bibnamefont {Zimmermann}}, \bibinfo {author} {\bibfnamefont
  {K.}~\bibnamefont {Shinotsuka}}, \ and\ \bibinfo {author} {\bibfnamefont
  {H.~E.}\ \bibnamefont {Assender}},\ }\bibfield  {title} {\enquote {\bibinfo
  {title} {Surface dynamics of a thin polystyrene film probed by low-energy
  muons},}\ }\href {\doibase 10.1103/PhysRevB.72.121401} {\bibfield  {journal}
  {\bibinfo  {journal} {Phys. Rev. B}\ }\textbf {\bibinfo {volume} {72}},\
  \bibinfo {pages} {121401} (\bibinfo {year} {2005})}\BibitemShut {NoStop}%
\bibitem [{\citenamefont {Kanaya}\ \emph {et~al.}(2015)\citenamefont {Kanaya},
  \citenamefont {Ogawa}, \citenamefont {Kishimoto}, \citenamefont {Inoue},
  \citenamefont {Suter},\ and\ \citenamefont {Prokscha}}]{Kanaya:15}%
  \BibitemOpen
  \bibfield  {author} {\bibinfo {author} {\bibfnamefont {T.}~\bibnamefont
  {Kanaya}}, \bibinfo {author} {\bibfnamefont {H.}~\bibnamefont {Ogawa}},
  \bibinfo {author} {\bibfnamefont {M.}~\bibnamefont {Kishimoto}}, \bibinfo
  {author} {\bibfnamefont {R.}~\bibnamefont {Inoue}}, \bibinfo {author}
  {\bibfnamefont {A.}~\bibnamefont {Suter}}, \ and\ \bibinfo {author}
  {\bibfnamefont {T.}~\bibnamefont {Prokscha}},\ }\bibfield  {title} {\enquote
  {\bibinfo {title} {Distribution of glass transition temperatures ${T}_{g}$ in
  polystyrene thin films as revealed by low-energy muon spin relaxation: A
  comparison with neutron reflectivity results},}\ }\href {\doibase
  10.1103/PhysRevE.92.022604} {\bibfield  {journal} {\bibinfo  {journal} {Phys.
  Rev. E}\ }\textbf {\bibinfo {volume} {92}},\ \bibinfo {pages} {022604}
  (\bibinfo {year} {2015})}\BibitemShut {NoStop}%
\bibitem [{\citenamefont {Mashita}\ \emph {et~al.}(2016)\citenamefont
  {Mashita}, \citenamefont {Kishimoto}, \citenamefont {Inoue}, \citenamefont
  {Koda}, \citenamefont {Kadono},\ and\ \citenamefont {Kanaya}}]{Mashita:16}%
  \BibitemOpen
  \bibfield  {author} {\bibinfo {author} {\bibfnamefont {R.}~\bibnamefont
  {Mashita}}, \bibinfo {author} {\bibfnamefont {H.}~\bibnamefont {Kishimoto}},
  \bibinfo {author} {\bibfnamefont {R.}~\bibnamefont {Inoue}}, \bibinfo
  {author} {\bibfnamefont {A.}~\bibnamefont {Koda}}, \bibinfo {author}
  {\bibfnamefont {R.}~\bibnamefont {Kadono}}, \ and\ \bibinfo {author}
  {\bibfnamefont {T.}~\bibnamefont {Kanaya}},\ }\bibfield  {title} {\enquote
  {\bibinfo {title} {{Dynamics of polybutadiene reinforced with unsaturated
  carboxylate studied by muon spin relaxation ($\mu${SR})}},}\ }\href {\doibase
  https://doi.org/10.1016/j.polymer.2016.07.050} {\bibfield  {journal}
  {\bibinfo  {journal} {Polymer}\ }\textbf {\bibinfo {volume} {105}},\ \bibinfo
  {pages} {510--515} (\bibinfo {year} {2016})}\BibitemShut {NoStop}%
\bibitem [{\citenamefont {Mashita}\ \emph {et~al.}(2025)\citenamefont
  {Mashita}, \citenamefont {Kishimoto}, \citenamefont {Inoue}, \citenamefont
  {Koda}, \citenamefont {Kadono},\ and\ \citenamefont {Kanaya}}]{Mashita:25}%
  \BibitemOpen
  \bibfield  {author} {\bibinfo {author} {\bibfnamefont {R.}~\bibnamefont
  {Mashita}}, \bibinfo {author} {\bibfnamefont {H.}~\bibnamefont {Kishimoto}},
  \bibinfo {author} {\bibfnamefont {R.}~\bibnamefont {Inoue}}, \bibinfo
  {author} {\bibfnamefont {A.}~\bibnamefont {Koda}}, \bibinfo {author}
  {\bibfnamefont {R.}~\bibnamefont {Kadono}}, \ and\ \bibinfo {author}
  {\bibfnamefont {T.}~\bibnamefont {Kanaya}},\ }\bibfield  {title} {\enquote
  {\bibinfo {title} {{Corrigendum to ``Dynamics of polybutadiene reinforced
  with unsaturated carboxylate studied by muon spin relaxation
  ($\mu$SR)''{$[$}Polymer {\bf 105} (2016) 18856{$]$}}},}\ }\href {\doibase
  https://doi.org/10.1016/j.polymer.2025.129357} {\bibfield  {journal}
  {\bibinfo  {journal} {Polymer}\ }\textbf {\bibinfo {volume} {341}},\ \bibinfo
  {pages} {129357} (\bibinfo {year} {2025})}\BibitemShut {NoStop}%
\bibitem [{\citenamefont {Pratt}\ \emph {et~al.}(2016)\citenamefont {Pratt},
  \citenamefont {Lancaster}, \citenamefont {Baker}, \citenamefont {Blundell},
  \citenamefont {Prokscha}, \citenamefont {Morenzoni}, \citenamefont {Suter},\
  and\ \citenamefont {Assender}}]{Pratt:16}%
  \BibitemOpen
  \bibfield  {author} {\bibinfo {author} {\bibfnamefont {F.~L.}\ \bibnamefont
  {Pratt}}, \bibinfo {author} {\bibfnamefont {T.}~\bibnamefont {Lancaster}},
  \bibinfo {author} {\bibfnamefont {P.~J.}\ \bibnamefont {Baker}}, \bibinfo
  {author} {\bibfnamefont {S.~J.}\ \bibnamefont {Blundell}}, \bibinfo {author}
  {\bibfnamefont {T.}~\bibnamefont {Prokscha}}, \bibinfo {author}
  {\bibfnamefont {E.}~\bibnamefont {Morenzoni}}, \bibinfo {author}
  {\bibfnamefont {A.}~\bibnamefont {Suter}}, \ and\ \bibinfo {author}
  {\bibfnamefont {H.~E.}\ \bibnamefont {Assender}},\ }\bibfield  {title}
  {\enquote {\bibinfo {title} {Nanoscale depth-resolved polymer dynamics probed
  by the implantation of low energy muons},}\ }\href {\doibase
  https://doi.org/10.1016/j.polymer.2016.07.078} {\bibfield  {journal}
  {\bibinfo  {journal} {Polymer}\ }\textbf {\bibinfo {volume} {105}},\ \bibinfo
  {pages} {516--525} (\bibinfo {year} {2016})}\BibitemShut {NoStop}%
\bibitem [{\citenamefont {Takeshita}\ \emph {et~al.}(2024)\citenamefont
  {Takeshita}, \citenamefont {Hori}, \citenamefont {Hiraishi}, \citenamefont
  {Okabe}, \citenamefont {Koda}, \citenamefont {Kawaguchi}, \citenamefont
  {Tanaka},\ and\ \citenamefont {Kadono}}]{Takeshita:24}%
  \BibitemOpen
  \bibfield  {author} {\bibinfo {author} {\bibfnamefont {S.}~\bibnamefont
  {Takeshita}}, \bibinfo {author} {\bibfnamefont {K.}~\bibnamefont {Hori}},
  \bibinfo {author} {\bibfnamefont {M.}~\bibnamefont {Hiraishi}}, \bibinfo
  {author} {\bibfnamefont {H.}~\bibnamefont {Okabe}}, \bibinfo {author}
  {\bibfnamefont {A.}~\bibnamefont {Koda}}, \bibinfo {author} {\bibfnamefont
  {D.}~\bibnamefont {Kawaguchi}}, \bibinfo {author} {\bibfnamefont
  {K.}~\bibnamefont {Tanaka}}, \ and\ \bibinfo {author} {\bibfnamefont
  {R.}~\bibnamefont {Kadono}},\ }\bibfield  {title} {\enquote {\bibinfo {title}
  {{Slow polymer dynamics in poly(3-hexylthiophene) probed by muon spin
  relaxation}},}\ }\href {\doibase 10.1063/5.0220611} {\bibfield  {journal}
  {\bibinfo  {journal} {J. Appl. Phys.}\ }\textbf {\bibinfo {volume} {136}},\
  \bibinfo {pages} {034701} (\bibinfo {year} {2024})}\BibitemShut {NoStop}%
\bibitem [{\citenamefont {Nakamura}\ \emph {et~al.}(2025)\citenamefont
  {Nakamura}, \citenamefont {Hiraishi}, \citenamefont {Okabe}, \citenamefont
  {Koda}, \citenamefont {Kumai}, \citenamefont {Pratt},\ and\ \citenamefont
  {Kadono}}]{Nakamura:25}%
  \BibitemOpen
  \bibfield  {author} {\bibinfo {author} {\bibfnamefont {J.~G.}\ \bibnamefont
  {Nakamura}}, \bibinfo {author} {\bibfnamefont {M.}~\bibnamefont {Hiraishi}},
  \bibinfo {author} {\bibfnamefont {H.}~\bibnamefont {Okabe}}, \bibinfo
  {author} {\bibfnamefont {A.}~\bibnamefont {Koda}}, \bibinfo {author}
  {\bibfnamefont {R.}~\bibnamefont {Kumai}}, \bibinfo {author} {\bibfnamefont
  {F.~L.}\ \bibnamefont {Pratt}}, \ and\ \bibinfo {author} {\bibfnamefont
  {R.}~\bibnamefont {Kadono}},\ }\bibfield  {title} {\enquote {\bibinfo {title}
  {Correlation between ferroelectricity and torsional motion of acetyl groups
  in tris(4-acetylphenyl)amine observed by muon spin relaxation},}\ }\href
  {\doibase 10.1063/5.0247652} {\bibfield  {journal} {\bibinfo  {journal} {J.
  Appl. Phys.}\ }\textbf {\bibinfo {volume} {137}},\ \bibinfo {pages} {044102}
  (\bibinfo {year} {2025})}\BibitemShut {NoStop}%
\bibitem [{\citenamefont {Kadono}\ and\ \citenamefont {Ito}(2025)}]{Kadono:25}%
  \BibitemOpen
  \bibfield  {author} {\bibinfo {author} {\bibfnamefont {R.}~\bibnamefont
  {Kadono}}\ and\ \bibinfo {author} {\bibfnamefont {T.~U.}\ \bibnamefont
  {Ito}},\ }\bibfield  {title} {\enquote {\bibinfo {title} {Distinguishing ion
  dynamics from muon diffusion in muon spin relaxation {II} --extension to
  paramagnetic muons},}\ }\href {\doibase 10.7566/JPSJ.94.064601} {\bibfield
  {journal} {\bibinfo  {journal} {J. Phys. Soc. Jpn.}\ }\textbf {\bibinfo
  {volume} {94}},\ \bibinfo {pages} {064601} (\bibinfo {year}
  {2025})}\BibitemShut {NoStop}%
\bibitem [{\citenamefont {Suter}\ and\ \citenamefont {Wojek}(2012)}]{musrfit}%
  \BibitemOpen
  \bibfield  {author} {\bibinfo {author} {\bibfnamefont {A.}~\bibnamefont
  {Suter}}\ and\ \bibinfo {author} {\bibfnamefont {B.M.}\ \bibnamefont
  {Wojek}},\ }\bibfield  {title} {\enquote {\bibinfo {title} {Musrfit: A free
  platform-independent framework for $\mu$sr data analysis},}\ }\href {\doibase
  https://doi.org/10.1016/j.phpro.2012.04.042} {\bibfield  {journal} {\bibinfo
  {journal} {Phys. Proc.}\ }\textbf {\bibinfo {volume} {30}},\ \bibinfo {pages}
  {69--73} (\bibinfo {year} {2012})}\BibitemShut {NoStop}%
\bibitem [{\citenamefont {Hiraishi}\ \emph {et~al.}(2022)\citenamefont
  {Hiraishi}, \citenamefont {Okabe}, \citenamefont {Koda}, \citenamefont
  {Kadono},\ and\ \citenamefont {Hosono}}]{Hiraishi:22}%
  \BibitemOpen
  \bibfield  {author} {\bibinfo {author} {\bibfnamefont {M.}~\bibnamefont
  {Hiraishi}}, \bibinfo {author} {\bibfnamefont {H.}~\bibnamefont {Okabe}},
  \bibinfo {author} {\bibfnamefont {A.}~\bibnamefont {Koda}}, \bibinfo {author}
  {\bibfnamefont {R.}~\bibnamefont {Kadono}}, \ and\ \bibinfo {author}
  {\bibfnamefont {H.}~\bibnamefont {Hosono}},\ }\bibfield  {title} {\enquote
  {\bibinfo {title} {Ambipolarity of diluted hydrogen in wide-gap oxides
  revealed by muon study},}\ }\href {\doibase 10.1063/5.0102204} {\bibfield
  {journal} {\bibinfo  {journal} {J. Appl. Phys.}\ }\textbf {\bibinfo {volume}
  {132}},\ \bibinfo {pages} {105701} (\bibinfo {year} {2022})}\BibitemShut
  {NoStop}%
\bibitem [{\citenamefont {Kadono}\ and\ \citenamefont
  {Hosono}(2023)}]{Kadono:24a}%
  \BibitemOpen
  \bibfield  {author} {\bibinfo {author} {\bibfnamefont {R.}~\bibnamefont
  {Kadono}}\ and\ \bibinfo {author} {\bibfnamefont {H.}~\bibnamefont
  {Hosono}},\ }\bibfield  {title} {\enquote {\bibinfo {title} {Ambipolarity of
  hydrogen in matter revealed by muons},}\ }\href {\doibase
  10.1080/00018732.2024.2413342} {\bibfield  {journal} {\bibinfo  {journal}
  {Adv. Phys.}\ }\textbf {\bibinfo {volume} {72}},\ \bibinfo {pages} {409}
  (\bibinfo {year} {2023})}\BibitemShut {NoStop}%
\bibitem [{\citenamefont {Stewart}(2013)}]{Stewart:13}%
  \BibitemOpen
  \bibfield  {author} {\bibinfo {author} {\bibfnamefont {J.~J.~P.}\
  \bibnamefont {Stewart}},\ }\bibfield  {title} {\enquote {\bibinfo {title}
  {Optimization of parameters for semiempirical methods {VI}: more
  modifications to the {NDDO} approximations and re-optimization of
  parameters},}\ }\href {\doibase 10.1007/s00894-012-1667-x} {\bibfield
  {journal} {\bibinfo  {journal} {J. Mol. Model.}\ }\textbf {\bibinfo {volume}
  {19}},\ \bibinfo {pages} {1--32} (\bibinfo {year} {2013})}\BibitemShut
  {NoStop}%
\bibitem [{\citenamefont {Hiraishi}\ \emph {et~al.}(2026)\citenamefont
  {Hiraishi}, \citenamefont {Takeshita}, \citenamefont {Okabe}, \citenamefont
  {Kojima}, \citenamefont {Koda}, \citenamefont {Iimura}, \citenamefont
  {Fukui}, \citenamefont {Hosono},\ and\ \citenamefont {Kadono}}]{Hiraishi:26}%
  \BibitemOpen
  \bibfield  {author} {\bibinfo {author} {\bibfnamefont {M.}~\bibnamefont
  {Hiraishi}}, \bibinfo {author} {\bibfnamefont {S.}~\bibnamefont {Takeshita}},
  \bibinfo {author} {\bibfnamefont {H.}~\bibnamefont {Okabe}}, \bibinfo
  {author} {\bibfnamefont {K.~M.}\ \bibnamefont {Kojima}}, \bibinfo {author}
  {\bibfnamefont {A.}~\bibnamefont {Koda}}, \bibinfo {author} {\bibfnamefont
  {S.}~\bibnamefont {Iimura}}, \bibinfo {author} {\bibfnamefont
  {K.}~\bibnamefont {Fukui}}, \bibinfo {author} {\bibfnamefont
  {H.}~\bibnamefont {Hosono}}, \ and\ \bibinfo {author} {\bibfnamefont
  {R.}~\bibnamefont {Kadono}},\ }\bibfield  {title} {\enquote {\bibinfo {title}
  {Relationship between local hydride ion dynamics and ionic conductivity in
  {LaH$_{3-2x}$O$_x$} inferred from $\mu${SR}},}\ }\href {\doibase
  10.1103/ll61-rx4f} {\bibfield  {journal} {\bibinfo  {journal} {Phys. Rev. B}\
  }\textbf {\bibinfo {volume} {113}},\ \bibinfo {pages} {064312} (\bibinfo
  {year} {2026})}\BibitemShut {NoStop}%
\bibitem [{\citenamefont {Fetters}\ \emph {et~al.}(1994)\citenamefont
  {Fetters}, \citenamefont {Lohse}, \citenamefont {Richter}, \citenamefont
  {Witten},\ and\ \citenamefont {Zirkel}}]{Fetters:94}%
  \BibitemOpen
  \bibfield  {author} {\bibinfo {author} {\bibfnamefont {L.~J.}\ \bibnamefont
  {Fetters}}, \bibinfo {author} {\bibfnamefont {D.~J.}\ \bibnamefont {Lohse}},
  \bibinfo {author} {\bibfnamefont {D.}~\bibnamefont {Richter}}, \bibinfo
  {author} {\bibfnamefont {T.~A.}\ \bibnamefont {Witten}}, \ and\ \bibinfo
  {author} {\bibfnamefont {A.}~\bibnamefont {Zirkel}},\ }\bibfield  {title}
  {\enquote {\bibinfo {title} {Connection between polymer molecular weight,
  density, chain dimensions, and melt viscoelastic properties},}\ }\href
  {\doibase 10.1021/ma00095a001} {\bibfield  {journal} {\bibinfo  {journal}
  {Macromolecules}\ }\textbf {\bibinfo {volume} {27}},\ \bibinfo {pages}
  {4639--4647} (\bibinfo {year} {1994})}\BibitemShut {NoStop}%
\bibitem [{\citenamefont {Fetters}\ \emph {et~al.}(2007)\citenamefont
  {Fetters}, \citenamefont {Lohse},\ and\ \citenamefont {Colby}}]{Mark:07}%
  \BibitemOpen
  \bibfield  {author} {\bibinfo {author} {\bibfnamefont {L.~J.}\ \bibnamefont
  {Fetters}}, \bibinfo {author} {\bibfnamefont {D.~J.}\ \bibnamefont {Lohse}},
  \ and\ \bibinfo {author} {\bibfnamefont {R.~H.}\ \bibnamefont {Colby}},\ }in\
  \href {\doibase https://doi.org/10.1007/978-0-387-69002-5} {\emph {\bibinfo
  {booktitle} {Physical Properties of Polymers Handbook}}},\ \bibinfo {editor}
  {edited by\ \bibinfo {editor} {\bibfnamefont {J.~E.}\ \bibnamefont {Mark}}}\
  (\bibinfo  {publisher} {Springer},\ \bibinfo {address} {New York, NY},\
  \bibinfo {year} {2007})\ \bibinfo {edition} {2nd}\ ed.,\ Chap.~\bibinfo
  {chapter} {25}, pp.\ \bibinfo {pages} {447--454}\BibitemShut {NoStop}%
\bibitem [{\citenamefont {Fox}\ and\ \citenamefont {Flory}(1950)}]{Fox:50}%
  \BibitemOpen
  \bibfield  {author} {\bibinfo {author} {\bibfnamefont {T.~G.}\ \bibnamefont
  {Fox}}\ and\ \bibinfo {author} {\bibfnamefont {P.~J.}\ \bibnamefont
  {Flory}},\ }\bibfield  {title} {\enquote {\bibinfo {title} {Second‐order
  transition temperatures and related properties of polystyrene. {I}. influence
  of molecular weight},}\ }\href {\doibase 10.1063/1.1699711} {\bibfield
  {journal} {\bibinfo  {journal} {J. Appl. Phys.}\ }\textbf {\bibinfo {volume}
  {21}},\ \bibinfo {pages} {581--591} (\bibinfo {year} {1950})}\BibitemShut
  {NoStop}%
\bibitem [{\citenamefont {Fox}\ and\ \citenamefont {Loshaek}(1955)}]{Fox:55}%
  \BibitemOpen
  \bibfield  {author} {\bibinfo {author} {\bibfnamefont {T.~G.}\ \bibnamefont
  {Fox}}\ and\ \bibinfo {author} {\bibfnamefont {S.}~\bibnamefont {Loshaek}},\
  }\bibfield  {title} {\enquote {\bibinfo {title} {Influence of molecular
  weight and degree of crosslinking on the specific volume and glass
  temperature of polymers},}\ }\href {\doibase
  https://doi.org/10.1002/pol.1955.120158006} {\bibfield  {journal} {\bibinfo
  {journal} {J. Polymer Science}\ }\textbf {\bibinfo {volume} {15}},\ \bibinfo
  {pages} {371--390} (\bibinfo {year} {1955})}\BibitemShut {NoStop}%
\bibitem [{\citenamefont {Simha}\ and\ \citenamefont {Boyer}(1962)}]{Simha:62}%
  \BibitemOpen
  \bibfield  {author} {\bibinfo {author} {\bibfnamefont {R.}~\bibnamefont
  {Simha}}\ and\ \bibinfo {author} {\bibfnamefont {R.~F.}\ \bibnamefont
  {Boyer}},\ }\bibfield  {title} {\enquote {\bibinfo {title} {On a general
  relation involving the glass temperature and coefficients of expansion of
  polymers},}\ }\href {\doibase 10.1063/1.1733201} {\bibfield  {journal}
  {\bibinfo  {journal} {J. Chem. Phys.}\ }\textbf {\bibinfo {volume} {37}},\
  \bibinfo {pages} {1003--1007} (\bibinfo {year} {1962})}\BibitemShut {NoStop}%
\end{thebibliography}
%

\end{document}